\documentclass[11pt,letterpaper]{article}

\usepackage[T1]{fontenc}
\usepackage[utf8]{inputenc}
\usepackage{amsmath,amssymb,bm}
\usepackage{newtxtext,newtxmath}
\usepackage{graphicx}
\usepackage{pdfpages}
\usepackage{xcolor}
\usepackage{booktabs}
\usepackage{longtable}
\usepackage{tabularx}
\usepackage{array}
\usepackage{placeins}
\usepackage{float}
\usepackage[font=small,labelfont=bf,labelsep=period]{caption}
\usepackage[numbers,sort&compress]{natbib}
\usepackage{geometry}
\usepackage{titlesec}
\usepackage{indentfirst}
\usepackage{enumitem}
\usepackage{needspace}
\usepackage{hyperref}

\graphicspath{{figures/}}

\definecolor{DescriptorBlue}{HTML}{376092}
\definecolor{DescriptorAccent}{HTML}{4F81BD}
\definecolor{DescriptorNavy}{HTML}{1A237E}

\titleformat{\section}
  {\color{DescriptorBlue}\bfseries\fontsize{14}{17}\selectfont}
  {}{0pt}{}
\titlespacing{\section}{0pt}{24pt}{5pt}
\titleformat{\subsection}
  {\color{DescriptorAccent}\bfseries\fontsize{11}{14}\selectfont}
  {}{0pt}{}
\titlespacing{\subsection}{0pt}{16pt}{4pt}
\titleformat{\subsubsection}
  {\color{DescriptorAccent}\bfseries\fontsize{11}{14}\selectfont}
  {}{0pt}{}
\titlespacing{\subsubsection}{0pt}{12pt}{3pt}
\titleformat{\paragraph}[runin]
  {\bfseries\itshape\fontsize{11}{14}\selectfont}
  {}{0pt}{}[.]
\titlespacing*{\paragraph}{0pt}{8pt}{0.5em}

\setlist[itemize]{leftmargin=1.5em,itemsep=3pt,topsep=4pt}
\renewcommand{\arraystretch}{1.25}
\makeatletter
\renewcommand{\maketitle}{%
  \begin{center}
    {\color{DescriptorNavy}\bfseries\fontsize{22}{26}\selectfont
      \@title\par}
    \vspace{10pt}
    {\color{DescriptorAccent}\rule{\textwidth}{1pt}\par}
    \vspace{18pt}
    {\fontsize{11}{14}\selectfont\@author\par}
  \end{center}
  \vspace{6pt}
}
\makeatother

\renewenvironment{abstract}
  {\section*{Abstract}\vspace{-2pt}}
  {\par\vspace{2pt}}

\hypersetup{
  pdftitle={A Magnetotransport Database for Nonmagnetic Materials Based on First-Principles Calculations},
  pdfauthor={Yuzhi Wang, Zhihao Liu, Tiannian Zhu, Zhong Fang, Hongming Weng, and Quansheng Wu},
  colorlinks=true,
  linkcolor=DescriptorBlue,
  citecolor=DescriptorBlue,
  urlcolor=DescriptorBlue
}

\newcommand{\btau}{B\tau}

\begin{document}

\title{A Magnetotransport Database for Nonmagnetic Materials Based on First-Principles Calculations}

\author{%
Yuzhi Wang\textsuperscript{1,2}, Zhihao Liu\textsuperscript{1,2}, Tiannian Zhu\textsuperscript{1,3}, Zhong Fang\textsuperscript{1,2}, Hongming Weng\textsuperscript{1,2,3}, and Quansheng Wu\textsuperscript{1,2,*}\\[6pt]
\textsuperscript{1}Beijing National Laboratory for Condensed Matter Physics and Institute of Physics,\\
Chinese Academy of Sciences, Beijing 100190, China\\
\textsuperscript{2}University of Chinese Academy of Sciences, Beijing 100049, China\\
\textsuperscript{3}Condensed Matter Physics Data Center of Chinese Academy of Sciences, Beijing 100190, China\\[6pt]
\textsuperscript{*}Corresponding author: \href{mailto:quansheng.wu@iphy.ac.cn}{quansheng.wu@iphy.ac.cn}%
}

\maketitle
\thispagestyle{empty}

\begin{abstract}
Magnetotransport exhibits a broad range of phenomena, among them nonsaturating, negative, anisotropic, and colossal magnetoresistance (MR), reflecting the varied ways in which magnetic fields and electronic structure shape charge transport. Existing materials databases do not jointly organize finite-field magnetoresistance, ordinary Hall response, and their angular dependence. Here we present a searchable first-principles reference database for 702 experimentally reported nonmagnetic metals and semimetals. Density-functional calculations, Wannier Hamiltonians, and semiclassical Boltzmann transport yield Fermi surfaces and magnetotransport responses resolved by field direction, crystallographic rotation plane, temperature, chemical-potential shift, and resistivity component. Normalized Fourier amplitudes provide compact descriptors of longitudinal angular responses and enable searches for similar harmonic content. In the 702-material set, cubic materials have the lowest median angular anisotropy, while the distributions for several noncubic crystal systems and space groups extend to larger values. Calculations for Bi, YSb, and MoAlB reproduce the principal angular or field-dependent features reported experimentally, and the same workflow predicts the angular magnetoresistance of WAlB. The database provides a consistent theoretical reference for interpreting magnetotransport measurements and planning field-rotation experiments.
\end{abstract}

\Needspace{0.50\textheight}
\section{Dataset Profile Table}

\begin{center}
  \small
  \setlength{\tabcolsep}{5pt}
  \renewcommand{\arraystretch}{1.16}
  \begin{tabularx}{\textwidth}{@{}p{0.23\textwidth}|X@{}}
    \hline
    \multicolumn{1}{@{}c|}{\textbf{Item}} & \multicolumn{1}{c@{}}{\textbf{Details}} \\
    \hline
    English title & A Magnetotransport Database for Nonmagnetic Materials Based on First-Principles Calculations \\
    \hline
    Corresponding author & Quansheng Wu; \href{mailto:quansheng.wu@iphy.ac.cn}{quansheng.wu@iphy.ac.cn} \\
    \hline
    Data authors & Yuzhi Wang, Zhihao Liu, Tiannian Zhu, Zhong Fang, Hongming Weng, and Quansheng Wu \\
    \hline
    Subject areas & Materials science; condensed-matter physics; scientific data \\
    \hline
    Subject areas Details & Electronic structures, Fermi surfaces, and semiclassical finite-field magnetotransport \\
    \hline
    Production time range & 2025--2026 \\
    \hline
    Geographical scope & Global \\
    \hline
    Spatial resolution & Not applicable \\
    \hline
    Data volume & 542 GB \\
    \hline
    Data format & ZIP archives containing Wannier90/WannierTools input, output, Hamiltonian, and Fermi-surface files (\texttt{.in}, \texttt{.win}, \texttt{.wout}, \texttt{\_hr.dat}, \texttt{.bxsf}); PDF documentation \\
    \hline
    Data repository & Magnetotransport Database (MTDB): \url{https://cmpdc.iphy.ac.cn/mtdb/} \\
    \hline
    Funding source & Strategic Priority Research Program (B) of the Chinese Academy of Sciences (Grant No.~XDB1710000); Beijing Municipal Science \& Technology Commission, Administrative Commission of Zhongguancun Science Park (Grant No.~Z251100003625025); Beijing Natural Science Foundation (Grant No.~Z260002); National Key R\&D Program of China (Grant Nos.~2024YFA1408400 and 2023YFA1607400); New Cornerstone Science Foundation (XPLORER PRIZE for H.W.) \\
    \hline
    Dataset composition & 702 experimentally reported nonmagnetic metals and semimetals (11 SOC and 691 w/o SOC transport branches); crystal structures, bands and projected density of states, Fermi surfaces, magnetoresistance and Hall responses, and angular descriptors \\
    \hline
  \end{tabularx}
\end{center}

\section{Background \& Summary}

Magnetotransport encompasses a wide range of phenomena, including, but not limited to, nonsaturating magnetoresistance \cite{Ali2014WTe2,Leahy2018SemimetalMR,Tafti2016LaSb}, negative magnetoresistance \cite{Huang2015TaAsNegMR,Li2015Cd3As2NegMR,vonHelmolt1993NegMR}, anisotropic magnetoresistance \cite{Thoutam2015WTe2Anisotropy,Peramaiyan2018NbAs2Anisotropy,Li2018Cd3As2AMR}, and colossal magnetoresistance \cite{Jin1994ColossalMR,Fontcuberta1996CMR}. These effects reflect the sensitivity of charge transport to the applied magnetic field and the underlying electronic structure. In particular, field- and angle-dependent measurements reveal how electronic structure influences magnetotransport. Semiclassically, carriers follow trajectories on constant-energy surfaces in reciprocal space, and the conductivity depends on their velocities along these trajectories and on carrier scattering \cite{Ziman1960Electrons,AshcroftMermin1976,Pippard1989Magnetoresistance,Shoenberg1984MagneticOscillations,Hurd1972Hall}. Accordingly, magnetoresistance and Hall responses depend on Fermi-surface geometry, carrier mobility, multiband transport, and the orientation of the magnetic field relative to the crystal axes \cite{Luo2015WTe2Hall}. Characterizing a material's magnetoresistance across magnetic-field strengths and orientations is therefore essential for understanding its magnetotransport behavior.

A broader infrastructure for systematic, cross-material studies is provided by high-throughput databases, which organize band structures, thermodynamic stability, phonons, and elastic properties within computational workflows \cite{Curtarolo2012AFLOWLIB,Jain2013MaterialsProject,Saal2013OQMD,Draxl2019NOMAD,Choudhary2020JARVIS}. Standardized band paths, materials-analysis libraries, and workflow-management tools support these calculations \cite{Setyawan2010HighThroughputBand,Ong2013Pymatgen,Mathew2017Atomate,Huber2020AiiDA}. Dedicated resources also provide zero-field electronic transport, thermoelectric transport, and reusable Wannier Hamiltonians \cite{Ricci2017TransportDatabase,Fang2024WenzhouTE,Na2022ThermoelectricDatabase,Choudhary2021WannierHamiltonians}. However, to our knowledge, a searchable collection of finite-field magnetoresistance and ordinary Hall curves calculated using consistent conditions and crystallographic conventions is not yet available. Preserving field and angular dependence, rather than reducing the results to scalar transport coefficients, would enable direct comparisons of response patterns across materials and measurement settings. Addressing this gap requires a computational framework capable of generating such field- and angle-resolved data.

One established route to generating these responses combines first-principles electronic structures with semiclassical Boltzmann transport. Interpolation methods provide the band energies and velocities required for semiclassical calculations \cite{Madsen2006BoltzTraP,Madsen2018BoltzTraP2}, while Wannier interpolation supplies a compact electronic-structure representation \cite{Yates2007WannierInterpolation,Mostofi2008Wannier90,Marzari2012WannierReview} that has been used to calculate finite-field magnetoresistance \cite{Zhang2019FermiSurfaceMR}. An earlier first-principles framework combined the Boltzmann equation with Wannier interpolation to calculate magnetic transport \cite{Liu2009MagneticTransport}. The ordinary Hall response can be obtained from the field-dependent conductivity within the same framework \cite{Ziman1960Electrons,Ong1991Hall}. Material-specific studies have reproduced measured field, temperature, and angular dependences of magnetoresistance and ordinary Hall responses in Cu, Bi, WP$_2$, ZrSiS, PtTe$_2$, Ru, ZrTe$_5$, and RuO$_2$ \cite{Zhang2019FermiSurfaceMR,Zhang2024ComplexHall,Pi2024RuHall,Pi2024ZrTe5,Peng2025RuO2Scaling}. This approach has also been extended to magnetic materials by including anomalous Hall conductivity, with calculations compared against measurements on Co$_3$Sn$_2$S$_2$ \cite{Liu2024MagneticMagnetotransport}; related first-principles Boltzmann calculations reproduce measured magnetoresistance and Hall trends in CrSb \cite{Peng2025CrSbScaling}. The relaxation-time approximation provides a practical basis for comparing field and angular dependences arising from the electronic structure. Recent work also cautions that a field-dependent resistivity--temperature curve alone is insufficient to identify a phase transition, highlighting the need to analyze the full magnetotransport response \cite{Zhang2025RhoTInnovation}.

Building on this computational framework, we construct an analysis set of 702 experimentally observed nonmagnetic metals and semimetals. It links Fermi surfaces to magnetoresistance and Hall responses resolved by reduced field, field direction, crystallographic rotation plane, temperature, chemical-potential shift, and resistivity component. Normalized Fourier amplitudes support cross-material searches for related longitudinal angular responses, while symmetry-resolved distributions quantify associations between crystal symmetry and angular anisotropy. Bi and Cu illustrate plane dependence and harmonic-amplitude searches. Comparisons with YSb and MoAlB measurements assess the calculated Hall and angular MR responses, and the same workflow predicts the angular response of WAlB.

\section{Value of the Data}

\begin{itemize}
  \item The dataset provides consistently calculated finite-field magnetoresistance, ordinary Hall response, and angular magnetotransport for 702 nonmagnetic metals and semimetals.
  \item Shared crystallographic conventions and calculation parameters allow response patterns to be compared across materials and measurement settings.
  \item Fermi surfaces, field-dependent curves, angular scans, and normalized Fourier descriptors support interpretation of experiments and searches for related angular responses.
  \item The collection can be used to prioritize materials and field-rotation planes for follow-up measurements and material-specific transport modeling.
\end{itemize}

\section{Methods}
\label{sec:methods}

The magnetic-field-dependent conductivity is obtained by solving the semiclassical Boltzmann equation within the relaxation-time approximation \cite{Chambers1952Transport,Ziman1960Electrons,Pippard1989Magnetoresistance,Zhang2019FermiSurfaceMR}. For band $n$, its contribution to the conductivity tensor is integrated over the Brillouin zone (BZ):
\begin{equation}
  \sigma^{(n)}_{ij}(\mathbf B)
  =
  e^2
  \int_{\mathrm{BZ}}
  \frac{d^3 k}{4\pi^3}
  \tau_n
  v_{n i}(\mathbf k)
  \bar v_{n j}(\mathbf k)
  \left(
    -\frac{\partial f_0}{\partial \varepsilon}
  \right)_{\varepsilon_{n\mathbf k}},
  \label{eq:boltzmann-conductivity}
\end{equation}
where $\tau_n$ is the relaxation time of band $n$, assumed to be independent of the wave vector $\mathbf k$ within that band, and $f_0(\varepsilon,T,\mu)$ is the Fermi--Dirac distribution. The band velocity is
\begin{equation}
  \mathbf v_n(\mathbf k)
  =\frac{1}{\hbar}\nabla_{\mathbf k}\varepsilon_n(\mathbf k),
  \label{eq:band-velocity}
\end{equation}
and its weighted average over the carrier's past trajectory is
\begin{equation}
  \bar{\mathbf v}_{n}(\mathbf k)
  =
  \int_{-\infty}^{0}
  \frac{dt}{\tau_n}
  e^{t/\tau_n}
  \mathbf v_n[\mathbf k_n(t)] .
  \label{eq:historical-velocity}
\end{equation}
The evolution of $\mathbf k_n(t)$ in the magnetic field is governed by
\begin{equation}
  \hbar\frac{d\mathbf k_n}{dt}
  =
  -e\,\mathbf v_n[\mathbf k_n(t)]\times \mathbf B ,
  \label{eq:kdot}
\end{equation}
with $\mathbf k_n(0)=\mathbf k$. Integrating Eq.~\eqref{eq:kdot} yields the trajectory $\mathbf k_n(t)$, along which the velocities are evaluated to obtain $\bar{\mathbf v}_n(\mathbf k)$ from Eq.~\eqref{eq:historical-velocity}.

For a field-independent relaxation time $\tau_n$, the conductivity contribution of band $n$ obeys the scaling relation \cite{Zhang2019FermiSurfaceMR,Peng2025RuO2Scaling}
\begin{equation}
  \frac{\sigma_{ij}^{(n)}(\mathbf B)}{\tau_n}
  = g_{ij}^{(n)}(\mathbf B\tau_n).
  \label{eq:band-tau-scaling}
\end{equation}
Here $g_{ij}^{(n)}$ denotes the band-dependent response as a function of the scaled field; the tensor $\boldsymbol{g}$ below sums these contributions when all bands share the same $\tau$.
In the database calculations, we use a common relaxation time $\tau_n=\tau$ for all bands. The total conductivity $\boldsymbol{\sigma}=\sum_n\boldsymbol{\sigma}^{(n)}$ then satisfies
\begin{equation}
  \frac{\boldsymbol{\sigma}(\mathbf B)}{\tau}
  = \boldsymbol{g}(\mathbf B\tau),
  \qquad
  \boldsymbol{\rho}(\mathbf B)\tau
  = \left[\boldsymbol{g}(\mathbf B\tau)\right]^{-1}.
  \label{eq:total-tau-scaling}
\end{equation}
The database reports $B\tau$ in T\,ps and $\rho_{ij}\tau$ in $\Omega$\,m\,s. For a chosen $\tau$, physical values are obtained as $B=(B\tau)/\tau$ and $\rho_{ij}=(\rho_{ij}\tau)/\tau$, using consistent time units. A relaxation time must be specified when comparing the calculated results with measurements at physical magnetic fields.

To characterize longitudinal angular responses and identify related patterns across materials, we expand the fixed-field angular dependence of $\rho_{ii}\tau$ in a truncated Fourier series. For a selected material, rotation plane, diagonal component, temperature, chemical-potential shift, and reduced field $\btau$, we write
\begin{equation}
  (\rho\tau)(\phi)=(\rho\tau)_0+\sum_{n=1}^{8}\left[a_n\cos(n\phi)+b_n\sin(n\phi)\right],
  \label{eq:fourier-expansion}
\end{equation}
where $(\rho\tau)_0$ is the angular mean and $\phi$ is the in-plane field angle. The Fourier coefficients are evaluated on the sampled angular grid and correspond to
\begin{equation}
  \begin{aligned}
  (\rho\tau)_0 &= \frac{1}{2\pi}\int_0^{2\pi}(\rho\tau)(\phi)\,d\phi,\\
  a_n &= \frac{1}{\pi}\int_0^{2\pi}(\rho\tau)(\phi)\cos(n\phi)\,d\phi,\\
  b_n &= \frac{1}{\pi}\int_0^{2\pi}(\rho\tau)(\phi)\sin(n\phi)\,d\phi.
  \end{aligned}
  \label{eq:fourier-coefficients}
\end{equation}
The harmonic amplitude and its normalized form are $A_n=\sqrt{a_n^2+b_n^2}$ and $R_n=A_n/|(\rho\tau)_0|$, respectively. We also calculate the peak-to-valley angular anisotropy ratio $\eta=[(\rho\tau)_{\max}-(\rho\tau)_{\min}]/(\rho\tau)_{\min}$, the normalized rms anisotropy $A_{\mathrm{rms}}=\sqrt{\langle[(\rho\tau)-(\rho\tau)_0]^2\rangle}/|(\rho\tau)_0|$, the dominant harmonic index $n^*=\arg\max_n R_n$, and its amplitude $R_{n^*}$. Here $\eta$ measures the peak-to-valley range relative to the minimum, whereas $A_{\mathrm{rms}}$ measures the rms deviation from the angular mean normalized by its absolute value.

For similarity searches, we compare the normalized harmonic amplitudes of two responses, $A$ and $B$, using the root-mean-square distance and its corresponding similarity score:
\begin{equation}
  d(A,B)=\sqrt{\frac{1}{N}\sum_{n=1}^{N}[R_n^{(A)}-R_n^{(B)}]^2},
  \qquad S(A,B)=\frac{1}{1+d(A,B)}.
  \label{eq:harmonic-similarity}
\end{equation}
Because this metric uses amplitudes only, it is invariant under an overall angular rotation and does not imply point-by-point angular agreement. An example of the Fourier analysis is shown in Fig.~\ref{fig:fourier}, and the corresponding database interface is shown in Appendix~C of the appendices file.

The first-principles calculations use density-functional theory as implemented in VASP \cite{Kresse1993VASP,Kresse1996Efficiency,Kresse1996VASP} and the PBE generalized-gradient approximation \cite{Perdew1996PBE}. Brillouin-zone meshes and high-symmetry band paths are generated automatically with pymatgen \cite{Ong2013Pymatgen}. We construct maximally localized Wannier tight-binding models for the bands near the Fermi level \cite{Marzari1997MLWF,Souza2001Wannier,Marzari2012WannierReview}; the models are generated with Wannier90 \cite{Mostofi2008Wannier90,Mostofi2014Wannier90,Pizzi2020Wannier90}. Fermi-surface analysis and magnetotransport calculations are performed with WannierTools \cite{Wu2018WannierTools}. The magnetoresistance and Hall responses are calculated for nonmagnetic materials within the semiclassical Boltzmann framework, where field-dependent carrier motion is driven by the Lorentz force. To balance numerical accuracy and computational cost in the high-throughput workflow, finite mesh and integration parameters are used; insufficient convergence may produce spurious negative magnetoresistance in some cases. If a calculation yields negative magnetoresistance, its numerical convergence can be examined by increasing the $k$-mesh parameters \texttt{Nk1}, \texttt{Nk2}, and \texttt{Nk3}, as well as the field-integration parameters \texttt{Nslice\_BTau\_Max} and \texttt{RKF45\_PERIODIC\_LEVEL} in \texttt{wt.in}. Convergence tests can help identify and eliminate such numerical artifacts.

The calculated results depend on the structural model and electronic-structure approximation, including the choice of experimental structure and lattice parameters, the PBE functional, the selected SOC branch, and the Wannier representation near the Fermi level. The high-throughput results provide a consistent basis for comparative screening. Quantitative predictions for a specific sample should therefore be assessed against its structure, scattering conditions, and relevant experimental measurements. The available calculation files can be downloaded for more stringent convergence tests and material-specific calculations.

\begin{figure*}[!t]
  \centering
  \includegraphics[width=0.7\textwidth,keepaspectratio]{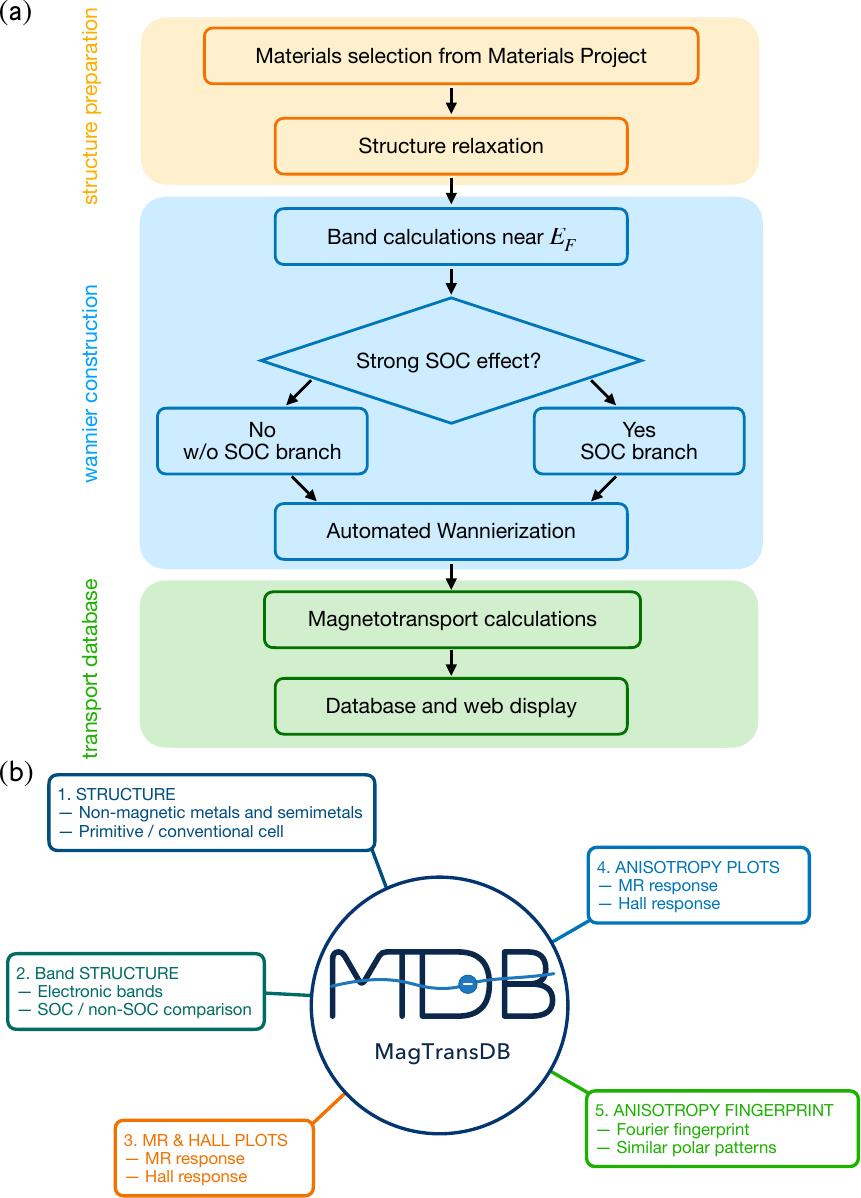}
  \caption{
  Combined overview of the first-principles magnetotransport database and its high-throughput workflow for the 702-material nonmagnetic analysis set. (a) The workflow from material selection and structure relaxation to band calculations near the Fermi level, SOC-branch selection, automated Wannierization, magnetotransport calculations, and database/web presentation. (b) The five primary linked web modules: Structure, Band Structure, MR \& Hall Plots, Anisotropy Plots, and Anisotropy Fingerprint. The Fermi-surface module is provided as an additional module. The orange, blue, and green backgrounds denote structure preparation, Wannier construction, and magnetotransport-database construction, respectively. The SOC branch is selected when the SOC effect substantially changes the electronic structure near the Fermi level; otherwise, the w/o SOC branch is used.
  }
  \label{fig:overview}
\end{figure*}

Figure~\ref{fig:overview} summarizes the complete high-throughput method. Panel (a) follows the calculation from material selection and structure relaxation through band-branch selection, Wannierization, magnetotransport calculations, and web presentation, while panel (b) shows how the structural, electronic, and transport records are organized in the database.

\paragraph{Structure preparation}
Experimentally observed nonmagnetic metals and semimetals are selected from the Materials Project \cite{Jain2013MaterialsProject}. Phonopy is used to construct the conventional and primitive cells \cite{Togo2023Phonopy}. The primitive cell is relaxed using VASP and used for electronic-structure and magnetotransport calculations, whereas the conventional cell defines the $ab$, $bc$, and $ac$ magnetic-field rotation planes.

\paragraph{Wannier construction}
The relaxed structures are recalculated with SOC and without SOC (w/o SOC). Agreement between the SOC and w/o SOC bands near the Fermi level is ranked using the root-mean-square energy difference $E_{\mathrm{rms}}$ for matched bands at corresponding $\mathbf{k}$ points on the mesh used for the self-consistent VASP calculations. For this comparison, each spectrum is referenced to its own Fermi energy, and the w/o SOC bands are counted twice to match the spin-resolved SOC band count. The $E_{\mathrm{rms}}$ comparison uses an energy window of $\pm 0.3$~eV around the Fermi level. Its magnitude serves as a reference for prioritizing band comparisons, not as an automatic criterion for selecting the SOC branch. The SOC and w/o SOC band structures of the selected candidates are then inspected for changes near the Fermi level. The final branch is chosen based on this inspection, as illustrated by the contrasting examples with smaller and larger $E_{\mathrm{rms}}$ values in Appendix~A of the appendices file. Within this resource-limited high-throughput workflow, we retain the w/o SOC Hamiltonian when the inspected Fermi-surface features remain largely unchanged, even if SOC modifies pocket sizes. When SOC substantially changes the Fermi-surface topology, connectivity, or directional dependence, we use the SOC Hamiltonian. The choice of a w/o SOC Hamiltonian reflects this screening and computational-cost balance. The current 702-material analysis set contains 11 SOC and 691 w/o SOC calculations. The branch used for every material, together with its Materials Project (MP) ID, Inorganic Crystal Structure Database (ICSD) ID, and space group, is listed in Appendix~B of the appendices file; the inventory is provided there. Our automated Wannier construction procedure is based on the approach described in Ref.~\cite{Zhang2018AutoWannier}.

\paragraph{Transport database}
WannierTools calculates magnetoconductivity within the semiclassical Boltzmann formalism \cite{Wu2018WannierTools,Zhang2019FermiSurfaceMR}. The resulting field- and angle-dependent transport data are organized using consistent crystallographic and measurement conventions, stored in the database, and made available through the web interface.

\section{Data Record}
\label{sec:data-record}

Panel (b) of Fig.~\ref{fig:overview} summarizes the five primary web modules, which connect each material's structure and electronic bands to its magnetotransport data. Records are organized by temperature, chemical-potential shift, reduced field $\btau$, rotation plane, resistivity component, and magnetic-field direction. The structure page links primitive and conventional cells in a shared Cartesian frame, with the conventional-cell axes defining the field-rotation planes used throughout the study; the band-structure page displays the selected SOC or w/o SOC branch along the calculation's high-symmetry path. The MR \& Hall page presents diagonal magnetoresistance and signed off-diagonal Hall responses, while the Anisotropy Plots page shows polar and Cartesian angular responses for longitudinal components and angular Hall curves for transverse components. The Anisotropy Fingerprint page provides Fourier-based descriptors and searches for longitudinal responses with similar harmonic content. An additional Fermi-surface module provides reciprocal-space views, two-dimensional sections, and extremal-orbit analysis. The angular-response examples shown for the Anisotropy Plots and Anisotropy Fingerprint modules use data at $T=130$~K. Representative interface screenshots and module descriptions are provided in Appendix~C of the appendices file; the database and its interactive web interface are available at \url{https://cmpdc.iphy.ac.cn/mtdb/}.

The supplementary information provides a clickable material index and two pages per material, compiling electronic-structure and representative magnetotransport plots for the 702 entries in the order of the material inventory in Appendix~B of the appendices file. Supplementary information and the appendices file associated with this article are available online at [URL].

\begin{figure*}[!t]
  \centering
  \includegraphics[width=0.98\textwidth,height=0.60\textheight,keepaspectratio]{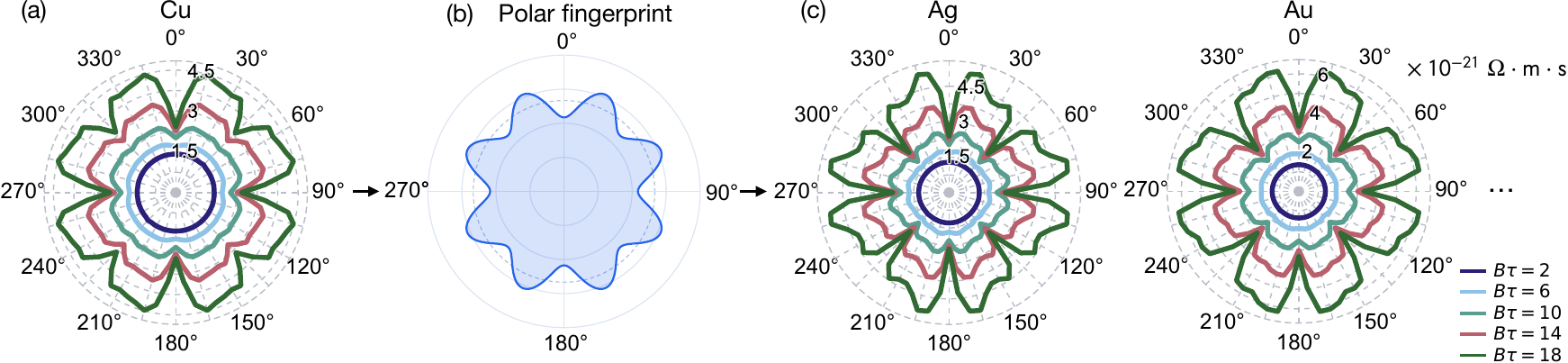}
  \caption{
  Harmonic representation and similarity search at $T=130$~K. (a) Calculated $\rho_{zz}\tau$ angular response of Cu for field rotation in the $ab$ plane at several values of $\btau$. (b) Normalized polar reconstruction of the Cu response at $\btau=18\ \mathrm{T\,ps}$ using Fourier coefficients up to $n=8$, retaining the phases of the included harmonics. (c) Highest-ranked materials obtained by comparing their normalized harmonic-amplitude spectra with that of Cu for the same rotation plane and resistivity component; the curves show $\rho_{zz}\tau$. The similarity metric uses only the normalized amplitudes and does not imply point-by-point angular agreement.
  }
  \label{fig:fourier}
\end{figure*}

The database can be used to examine longitudinal angular responses through their Fourier content. The Anisotropy Fingerprint module applies this descriptor to fixed-field curves of $\rho_{ii}\tau$; conventional magnetoresistance is separately defined as $[\rho_{ii}(B)-\rho_{ii}(0)]/\rho_{ii}(0)$. Figure~\ref{fig:fourier} demonstrates the analysis for Cu at $T=130$~K: panel (a) shows the calculated $\rho_{zz}\tau$ response for field rotation in the $ab$ plane at several $\btau$ values, panel (b) its phase-preserving polar reconstruction at $\btau=18\ \mathrm{T\,ps}$, and panel (c) materials ranked by similarity to Cu for the same rotation plane and resistivity component. The search uses eight Fourier harmonics and compares normalized harmonic amplitudes, rather than point-by-point angular values. The screening procedure used to identify representative angular-anisotropy shapes is described below. The Anisotropy Fingerprint module can also be used to explore other materials with similar shapes.

\FloatBarrier

Representative angular-anisotropy curves were screened separately for each resistivity component and rotation plane, using data at $T=130$~K, $\mu=0$~meV, and $\btau=18$~T\,ps. We used Fourier features and the local outlier factor (LOF) to identify candidate shapes, then reviewed candidates for distinct profiles while allowing for rotation, reflection, and amplitude rescaling. The full screening procedure is described in Appendix~D of the appendices file. Figures~\ref{fig:unusual-fingerprint-rarb}--\ref{fig:unusual-fingerprint-rcra} show the 32, 36, and 26 representative curves, respectively. They include two-, four-, six-, and eight-peak patterns, as well as less symmetric shapes. An elevated LOF score indicates a locally uncommon shape, not necessarily an unusual transport mechanism.

\begin{figure}[p]
  \centering
  \includegraphics[width=0.98\textwidth,height=0.98\textheight,keepaspectratio]{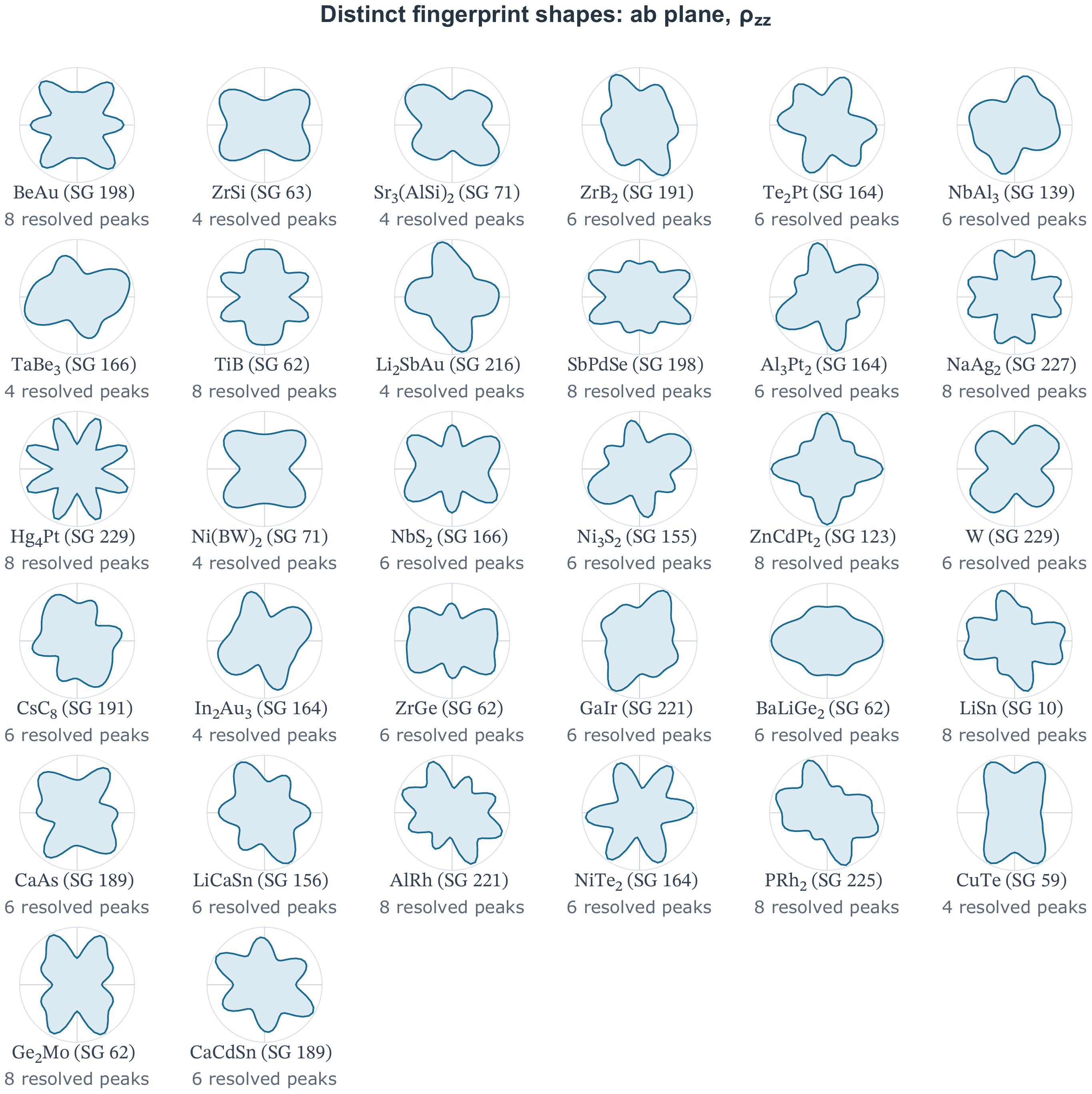}
  \caption{
  Representative $\rho_{zz}$ angular-anisotropy shapes for field rotation in the $ab$ plane at $T=130$~K, $\mu=0$~meV, and $\btau=18$~T\,ps. The 32 curves were screened for distinct normalized profiles, treating angular rotations, reflections, and amplitude rescaling as equivalent. The examples span four-, six-, and eight-peak patterns and identify the material, space group, and number of resolved peaks.
  }
  \label{fig:unusual-fingerprint-rarb}
\end{figure}

\clearpage

\begin{figure}[p]
  \centering
  \includegraphics[width=0.98\textwidth,height=0.79\textheight,keepaspectratio]{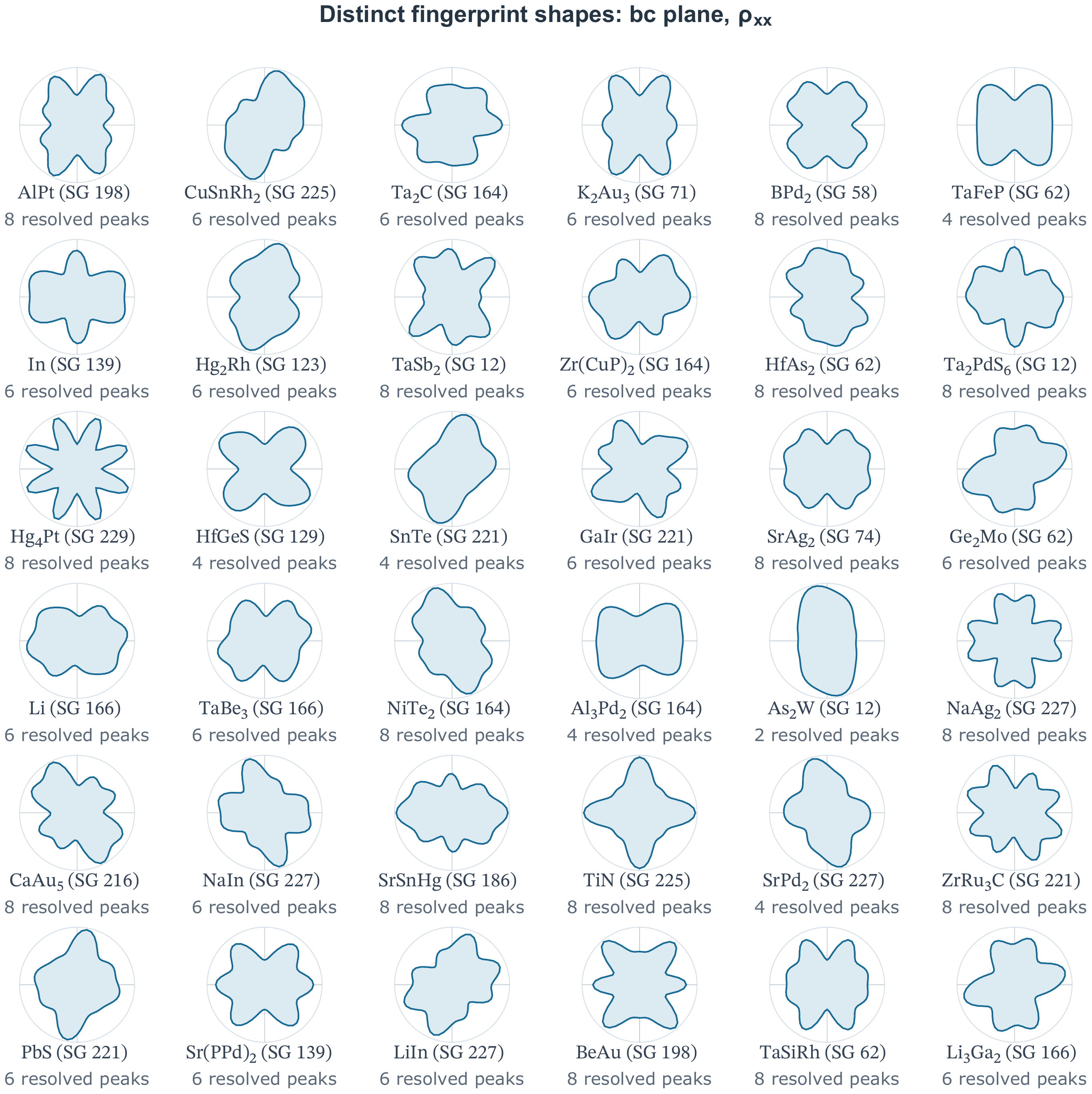}
  \caption{
  Representative $\rho_{xx}$ angular-anisotropy shapes for field rotation in the $bc$ plane at $T=130$~K, $\mu=0$~meV, and $\btau=18$~T\,ps. The 36 curves were screened and normalized as described for Fig.~\ref{fig:unusual-fingerprint-rarb}.
  }
  \label{fig:unusual-fingerprint-rbrc}
\end{figure}

\clearpage

\begin{figure}[p]
  \centering
  \includegraphics[width=0.98\textwidth,height=0.79\textheight,keepaspectratio]{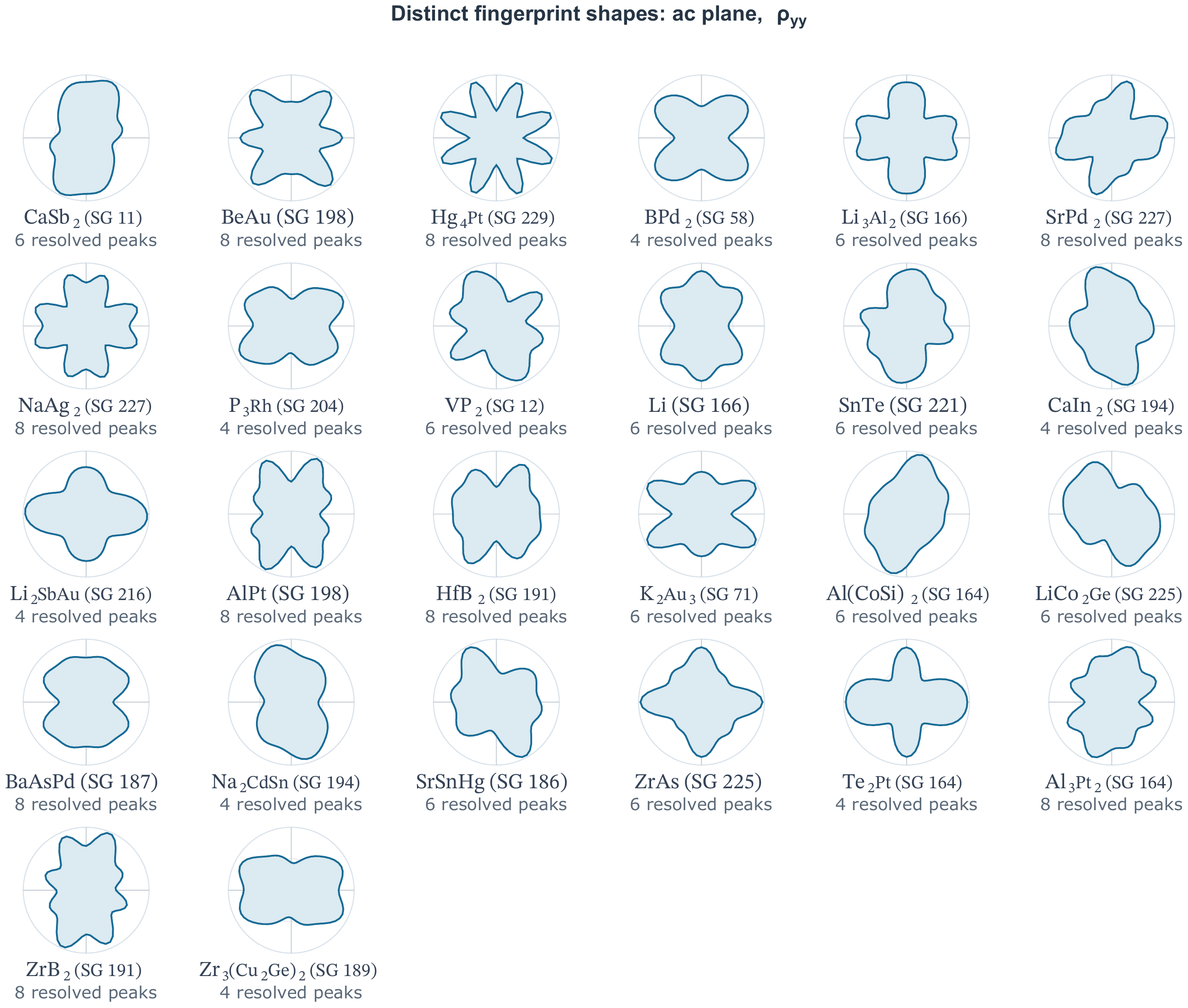}
  \caption{
  Representative $\rho_{yy}$ angular-anisotropy shapes for field rotation in the $ac$ plane at $T=130$~K, $\mu=0$~meV, and $\btau=18$~T\,ps. The 26 curves were screened and normalized as described for Fig.~\ref{fig:unusual-fingerprint-rarb}.
  }
  \label{fig:unusual-fingerprint-rcra}
\end{figure}

\FloatBarrier
\clearpage

\begin{figure}[H]
  \centering
  \includegraphics[width=0.98\textwidth]{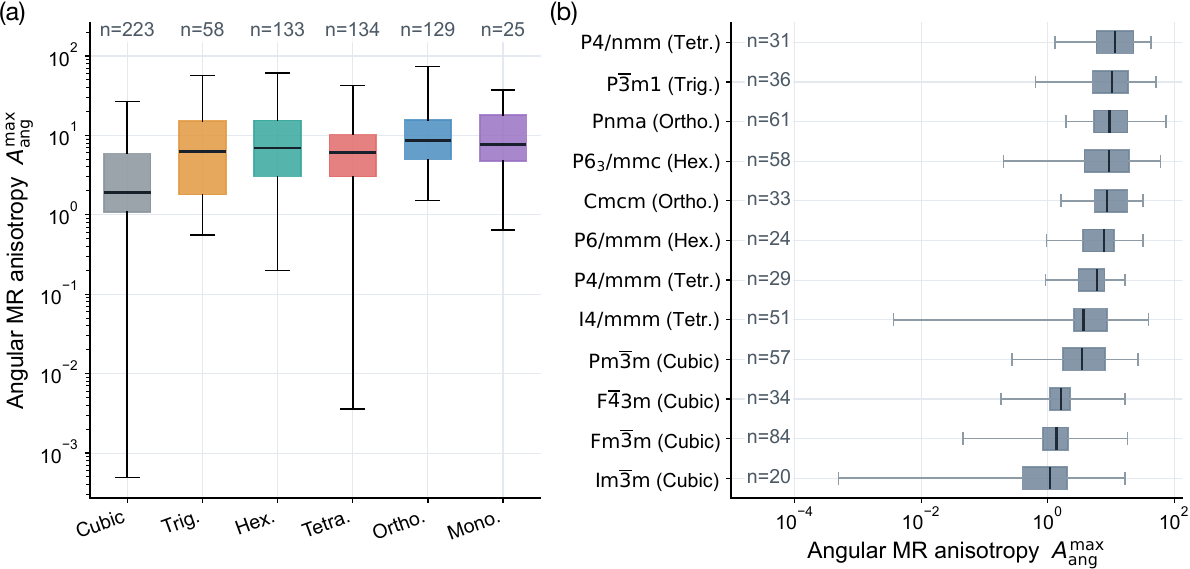}
  \caption{
  Symmetry-resolved distributions of the maximum angular MR anisotropy $A_{\mathrm{ang}}^{\max}$ for a dataset of 702 materials, shown as box-and-whisker plots. In each plot, the center line marks the median, the box spans the interquartile range, and the whiskers extend to the minimum and maximum observed values. (a) Distributions grouped by crystal system. (b) Distributions for space groups represented by at least 20 materials; the corresponding crystal system and sample count $n$ are indicated for each group. Higher positions in (a) or farther-right positions in (b) indicate larger angular anisotropy. The logarithmic axes allow the broad range of anisotropy values to be displayed.
  }
  \label{fig:amr-crystal-system}
\end{figure}

The database also provides a symmetry-resolved summary of angular anisotropy across the materials in the dataset, as shown in Fig.~\ref{fig:amr-crystal-system}. At $\mu=0$~meV and $\btau=10\ \mathrm{T\,ps}$, we evaluate the peak-to-valley angular anisotropy ratio $\eta$ (defined in \hyperref[sec:methods]{Methods}) for all nine combinations of the longitudinal resistivity components $\rho_{xx}$, $\rho_{yy}$, and $\rho_{zz}$ and the conventional-cell $ab$, $bc$, and $ac$ rotation planes. For each material, $A_{\mathrm{ang}}^{\max}$ is the largest of these nine values. It summarizes the strongest response among the sampled component--plane combinations, which may differ between materials; it is therefore a component--plane-dependent descriptor rather than an intrinsic material constant.

In Fig.~\ref{fig:amr-crystal-system}(a), cubic materials have a lower median anisotropy than the other crystal systems in this dataset. The space-group-resolved distributions in Fig.~\ref{fig:amr-crystal-system}(b) are consistent with this trend: the cubic groups $F\bar{4}3m$, $Fm\bar{3}m$, and $Im\bar{3}m$, each represented by at least 20 materials, have comparatively low medians. This dataset-level association makes cubic symmetry a useful indicator when screening for lower angular anisotropy, although the magnitude for an individual material also depends on its Fermi-surface geometry and carrier dynamics. Symmetry statistics can therefore help prioritize materials when searching for strong angular MR, while material-specific calculations remain necessary for quantitative assessment.

\FloatBarrier

\section{Technical Validation}
\label{sec:results}

We examine representative magnetoresistance and Hall responses and compare them with available measurements. The electronic-structure and Wannier calculations use the primitive cell, whereas the magnetic-field vectors are constructed in the conventional-cell $ab$, $bc$, and $ac$ planes. Because both cells share the same Cartesian reference frame, these field directions can be used consistently in the primitive-cell transport calculation. Reporting the results using the conventional-cell rotation planes facilitates direct comparison with experimental field-rotation measurements.

\begin{figure}[H]
  \centering
  \includegraphics[width=1\textwidth,keepaspectratio]{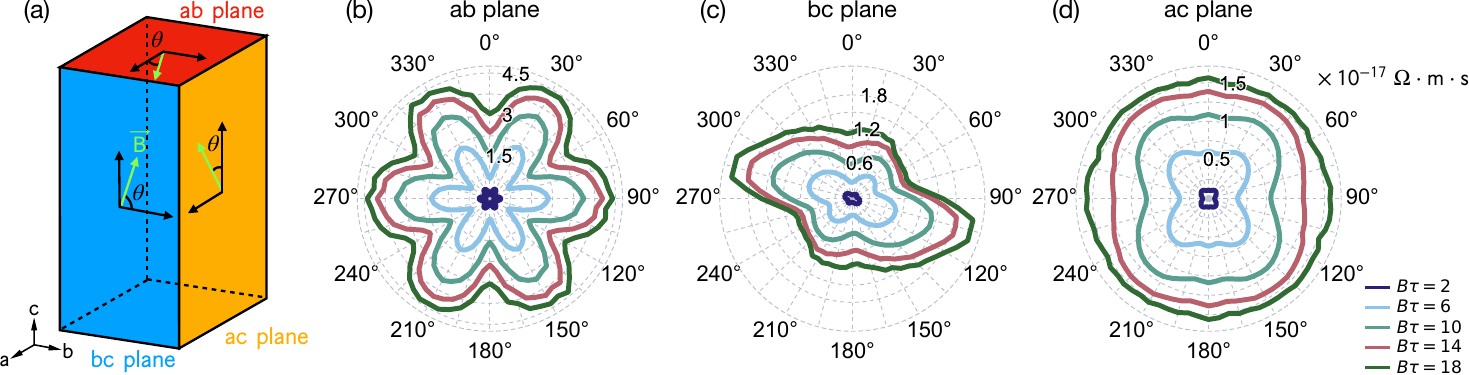}
  \caption{
  Angular magnetotransport response of Bi at $T=130$~K in conventional-cell rotation planes. (a) Conventional cell used to define the $ab$, $bc$, and $ac$ planes; $\theta$ is the in-plane field angle. (b)--(d) Polar responses for field rotation in the $ab$, $bc$, and $ac$ planes, respectively. Colors denote $\btau=2$, 6, 10, 14, and 18~$\mathrm{T\cdot ps}$. The response and its amplitude vary strongly with rotation plane.
  }
  \label{fig:anisotropic}
\end{figure}

Each angular scan is specified by its rotation plane, resistivity component, temperature, chemical-potential shift, and reduced field $\btau$. Fig.~\ref{fig:anisotropic} illustrates this representation for Bi. Panel (a) defines the conventional-cell planes, and panels (b)--(d) show the corresponding polar responses. The three rotations produce distinct angular patterns: the $ab$ response is multilobed, whereas the $bc$ and $ac$ responses differ in amplitude and angular phase. This response exhibits the plane-dependent character reported for Bi in Ref.~\cite{Collaudin2015BiAMR}.

\begin{figure*}[!t]
  \centering
  \includegraphics[width=1\textwidth,keepaspectratio]{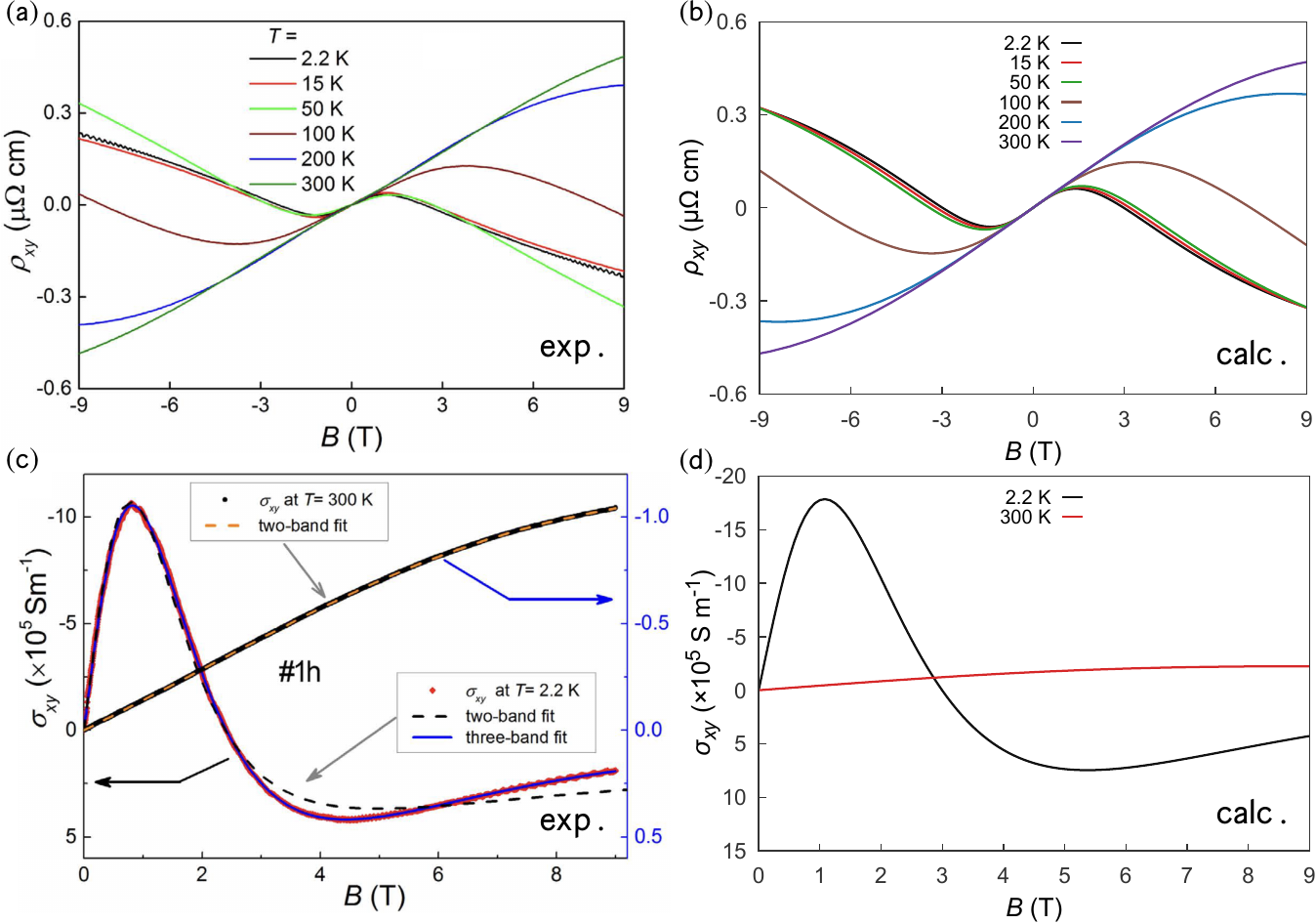}
  \caption{
Hall-response comparison for YSb. (a) Measured Hall resistivity $\rho_{xy}$ and (c) Hall conductivity $\sigma_{xy}$, adapted from Fig.~3(a) and 3(b) of Ref.~\cite{Pavlosiuk2016YSbHall} (\copyright\ 2016 The Author(s)), CC BY 4.0 (\url{https://creativecommons.org/licenses/by/4.0/}). The measured panels were cropped and rearranged. (b), (d) Calculated responses from this work.
}
  \label{fig:hall-compare}
\end{figure*}

YSb provides a field-dependent Hall example. Its nonlinear Hall resistivity and conductivity were measured in Ref.~\cite{Pavlosiuk2016YSbHall}. For this comparison, YSb was calculated using the Materials Project structure. Figure~\ref{fig:hall-compare}(a) shows the measured Hall resistivity $\rho_{xy}$ over a range of temperatures, while panel (b) presents the corresponding calculated curves. Both show a nonlinear field dependence whose form varies with temperature, and the calculation captures the main field-dependent behavior of the measurement. Panels (c) and (d) compare the measured and calculated Hall conductivity $\sigma_{xy}$, respectively. The measured conductivity in panel (c) is shown at 2.2 and 300~K together with two- and three-band fits reported in Ref.~\cite{Pavlosiuk2016YSbHall}; the calculated curves in panel (d) illustrate the contrasting field dependence at these two temperatures. Together, the resistivity and conductivity comparisons show how the Hall response evolves with both field and temperature. Within the present model, its nonlinear field dependence reflects the multiband Fermi-surface geometry.

\begin{figure}[H]
  \centering
  \includegraphics[width=1\textwidth,keepaspectratio]{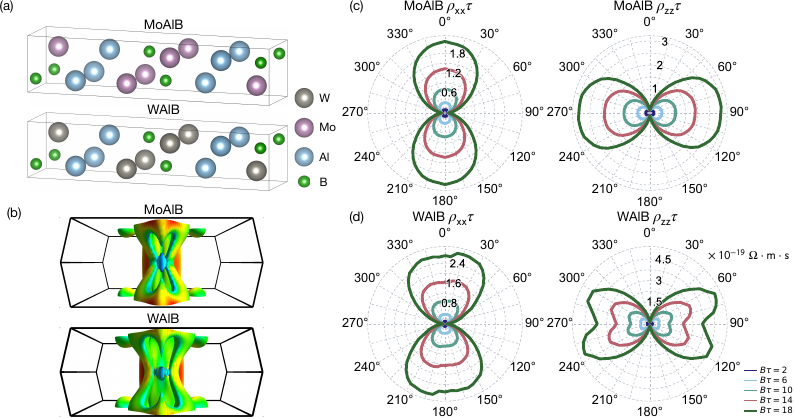}
  \caption{
  Calculated angular magnetoresistance responses for MoAlB and WAlB. (a) Crystal structures of MoAlB and WAlB rendered with VESTA~\cite{Momma2011VESTA}. (b) Fermi surfaces calculated without SOC and rendered with FermiSurfer~\cite{Kawamura2019FermiSurfer}. (c) Calculated MoAlB angular responses $\rho_{xx}\tau$ and $\rho_{zz}\tau$, which reproduce the main angular patterns reported experimentally in Ref.~\cite{Huang2023MoAlBMR}. (d) Predicted WAlB angular responses for $\rho_{xx}\tau$ and $\rho_{zz}\tau$, which provide targets for future field-rotation measurements.
  }
  \label{fig:moalb-walb}
\end{figure}

Figure~\ref{fig:moalb-walb} presents calculated angular magnetoresistance responses for MoAlB and WAlB. For MoAlB, the calculated curves in panel (c) reproduce the main angular patterns reported experimentally in Ref.~\cite{Huang2023MoAlBMR}. Panel (d) shows predicted angular magnetoresistance responses for WAlB, which has not yet been measured experimentally.

The related transition-metal--Al--B structures are shown in Fig.~\ref{fig:moalb-walb}(a). Their w/o SOC Fermi surfaces contain similar extended sheets [Fig.~\ref{fig:moalb-walb}(b)]. The calculated MoAlB responses in Fig.~\ref{fig:moalb-walb}(c) reproduce the principal angular patterns reported in the experimental study~\cite{Huang2023MoAlBMR}, including the two-lobed response. Figure~\ref{fig:moalb-walb}(d) presents predicted WAlB $\rho_{xx}\tau$ and $\rho_{zz}\tau$ responses at several reduced-field values. The calculations predict a predominantly two-lobed angular response for $\rho_{xx}\tau$ and a more complex, approximately four-lobed pattern for $\rho_{zz}\tau$. These component-dependent patterns and their evolution with field provide specific predictions for future angular magnetoresistance measurements on WAlB.

\FloatBarrier

\section{Usage Notes}
\label{sec:usage-notes}

The database can be accessed through the web interface at \url{https://cmpdc.iphy.ac.cn/mtdb/}. Search for a material by its chemical formula or database identifier, then use the linked structure and space-group information to confirm that the selected record is the intended crystallographic entry. The material inventory in Appendix~B of the appendices file provides the corresponding identifiers and calculation branch when records need to be cross-checked.

The high-throughput results provide a reference for screening and comparison. For further material-specific calculations, users can download the available Wannier input files, Hamiltonians, and WannierTools input files from the website and perform more stringent convergence tests or calculations with refined parameters.

To examine a transport response, select the relevant rotation plane, resistivity component, temperature, chemical-potential shift, reduced field, and field direction. Matching these conditions is important when comparing two materials or relating a calculation to an experiment. The structure and band pages provide context for the selected rotation plane, field direction, and electronic branch; the MR and Hall pages show field-dependent longitudinal and transverse responses, while the anisotropy pages show their angular dependence.

For longitudinal angular curves, the fingerprint view can be used to inspect the polar reconstruction and harmonic spectrum, or to find materials with similar normalized harmonic-amplitude distributions. Such matches indicate related harmonic content, not necessarily the same angular phase or point-by-point curve. The Fermi-surface views and orbit analysis can then help interpret the transport trends. Treat calculated values as predictions within the stated computational model, and compare them with measurements only after matching the rotation plane, field direction, and other relevant conditions. Appendix~C of the appendices file contains screenshots and concise descriptions of the available interface modules.

\section{Data Availability}

The magnetotransport dataset is publicly available under the Creative Commons Attribution 4.0 International License (CC BY 4.0; \url{https://creativecommons.org/licenses/by/4.0/}). The database generated and analyzed in this study, together with its interactive web interface, is publicly available at \url{https://cmpdc.iphy.ac.cn/mtdb/}.

\section{Code Availability}

The magnetotransport calculations were performed using WannierTools \cite{Wu2018WannierTools}. The WannierTools software is open-source and publicly available.

\pdfbookmark[1]{References}{references}

\section{Author Contributions}

Q. Wu conceived and supervised the project. Y. Wang developed the computational codes, performed high-throughput calculations, and drafted the initial manuscript. All other authors contributed to the discussion of the results and the interpretation of the data, and participated in reviewing and revising the manuscript. 

\section{Competing Interests}

The authors declare no competing interests.

\section{Acknowledgements}

The authors thank Junfeng Qiao, Giovanni Pizzi, and Nicola Marzari for useful discussions. This work was supported by the Strategic Priority Research Program (B) of the Chinese Academy of Sciences (CAS) (Grant No.~XDB1710000); the Beijing Municipal Science \& Technology Commission, Administrative Commission of Zhongguancun Science Park (Grant No.~Z251100003625025); the Beijing Natural Science Foundation (Grant No.~Z260002); and the National Key R\&D Program of China (Grant Nos.~2024YFA1408400 and 2023YFA1607400). H.W. is also supported by the New Cornerstone Science Foundation through the XPLORER PRIZE.

\section{Disclosure of AI Use}

Generative AI tools were used to assist in developing the database website and selecting representative angular-anisotropy curves for Figs.~\ref{fig:unusual-fingerprint-rarb}--\ref{fig:unusual-fingerprint-rcra}.

\clearpage
\includepdf[pages=-,pagecommand={},fitpaper=true]{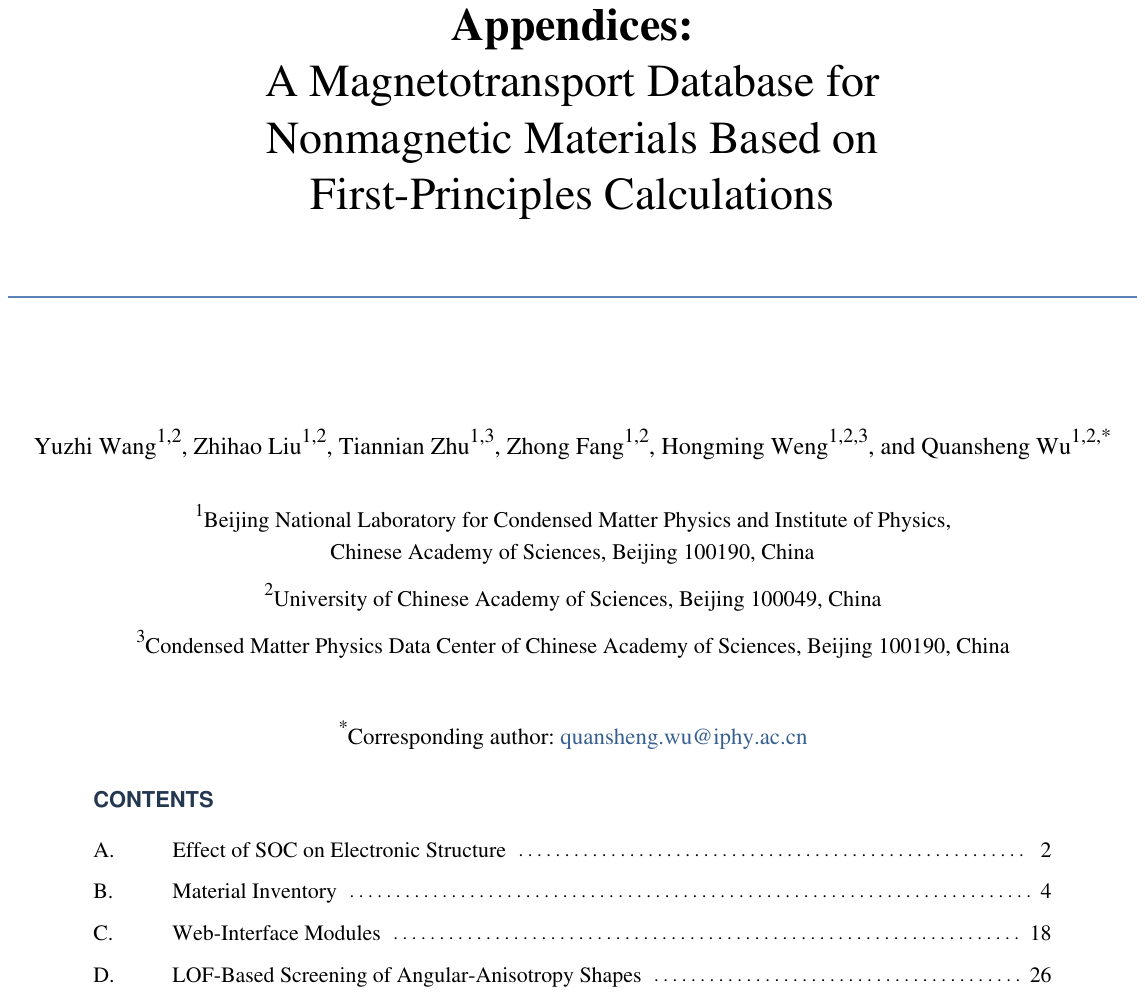}
\includepdf[pages=-,pagecommand={},fitpaper=true]{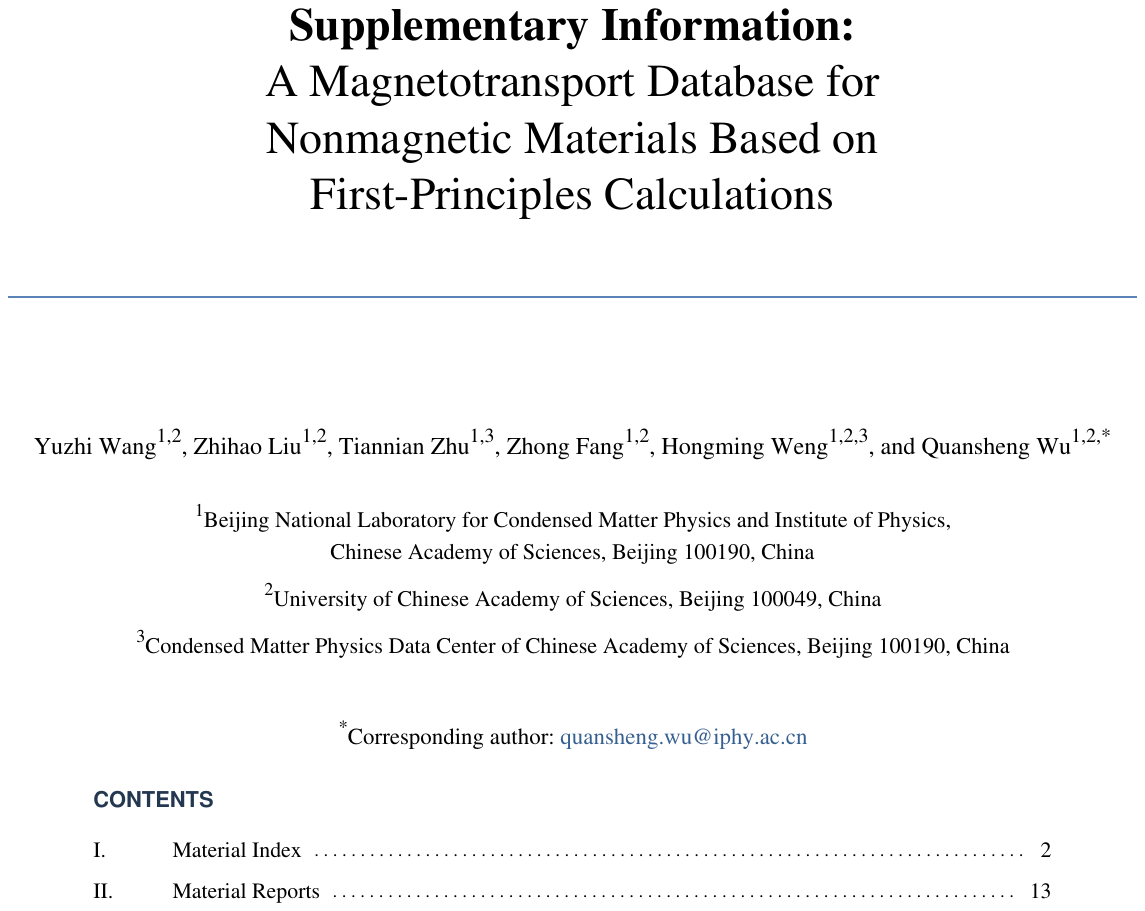}


\begin{thebibliography}{62}
\providecommand{\natexlab}[1]{#1}
\providecommand{\url}[1]{#1}
\expandafter\ifx\csname urlstyle\endcsname\relax\else
  \urlstyle{same}\fi
\expandafter\ifx\csname href\endcsname\relax
  \DeclareUrlCommand\doi{\urlstyle{rm}}
  \def\eprint#1#2{#2}
\else
  \def\doi#1{\href{https://doi.org/#1}{\nolinkurl{#1}}}
  \let\eprint\href
\fi

\bibitem[Ali et~al.(2014)Ali, Xiong, Flynn, Tao, Gibson, Schoop, Liang,
  Haldolaarachchige, Hirschberger, Ong, and Cava]{Ali2014WTe2}
Ali M~N, Xiong J, Flynn S, et~al.
\newblock Large, non-saturating magnetoresistance in {WTe$_2$}\allowbreak[J].
\newblock \href{https://doi.org/10.1038/nature13763}{Nature, 2014,
  514\allowbreak (7521): 205-208}.

\bibitem[Leahy et~al.(2018)Leahy, Lin, Siegfried, Treglia, Song, Nandkishore,
  and Lee]{Leahy2018SemimetalMR}
Leahy I~A, Lin Y~P, Siegfried P~E, et~al.
\newblock Nonsaturating large magnetoresistance in semimetals\allowbreak[J].
\newblock \href{https://doi.org/10.1073/pnas.1808747115}{Proceedings of the
  National Academy of Sciences, 2018, 115\allowbreak (42): 10570-10575}.

\bibitem[Tafti et~al.(2016)Tafti, Gibson, Kushwaha, Haldolaarachchige, and
  Cava]{Tafti2016LaSb}
Tafti F~F, Gibson Q~D, Kushwaha S~K, et~al.
\newblock Resistivity plateau and extreme magnetoresistance in
  {LaSb}\allowbreak[J].
\newblock \href{https://doi.org/10.1038/nphys3581}{Nature Physics, 2016,
  12\allowbreak (3): 272-277}.

\bibitem[Huang et~al.(2015)Huang, Zhao, Long, Wang, Chen, Yang, Liang, Xue,
  Weng, Fang, Dai, and Chen]{Huang2015TaAsNegMR}
Huang X, Zhao L, Long Y, et~al.
\newblock Observation of the Chiral-Anomaly-Induced Negative Magnetoresistance
  in 3D Weyl Semimetal {TaAs}\allowbreak[J].
\newblock \href{https://doi.org/10.1103/PhysRevX.5.031023}{Physical Review X,
  2015, 5\allowbreak (3): 031023}.

\bibitem[Li et~al.(2015)Li, Wang, Liu, Wang, Liao, and Yu]{Li2015Cd3As2NegMR}
Li C~Z, Wang L~X, Liu H, et~al.
\newblock Giant negative magnetoresistance induced by the chiral anomaly in
  individual {Cd$_3$As$_2$} nanowires\allowbreak[J].
\newblock \href{https://doi.org/10.1038/ncomms10137}{Nature Communications,
  2015, 6\allowbreak (1): 10137}.

\bibitem[von Helmolt et~al.(1993)von Helmolt, Wecker, Holzapfel, Schultz, and
  Samwer]{vonHelmolt1993NegMR}
von Helmolt R, Wecker J, Holzapfel B, et~al.
\newblock Giant negative magnetoresistance in perovskitelike
  La$_{2/3}$Ba$_{1/3}$MnO$_x$ ferromagnetic films\allowbreak[J].
\newblock \href{https://doi.org/10.1103/PhysRevLett.71.2331}{Physical Review
  Letters, 1993, 71\allowbreak (14): 2331-2333}.

\bibitem[Thoutam et~al.(2015)Thoutam, Wang, Xiao, Das, Luican-Mayer, Divan,
  Crabtree, and Kwok]{Thoutam2015WTe2Anisotropy}
Thoutam L~R, Wang Y~L, Xiao Z~L, et~al.
\newblock Temperature-Dependent Three-Dimensional Anisotropy of the
  Magnetoresistance in {WTe$_2$}\allowbreak[J].
\newblock \href{https://doi.org/10.1103/PhysRevLett.115.046602}{Physical Review
  Letters, 2015, 115\allowbreak (4): 046602}.

\bibitem[Peramaiyan et~al.(2018)Peramaiyan, Sankar, Muthuselvam, and
  Lee]{Peramaiyan2018NbAs2Anisotropy}
Peramaiyan G, Sankar R, Muthuselvam I~P, et~al.
\newblock Anisotropic magnetotransport and extremely large magnetoresistance in
  {NbAs$_2$} single crystals\allowbreak[J].
\newblock \href{https://doi.org/10.1038/s41598-018-24823-z}{Scientific Reports,
  2018, 8\allowbreak (1): 6414}.

\bibitem[Li et~al.(2018)Li, Wang, He, Wang, and Shen]{Li2018Cd3As2AMR}
Li H, Wang H~W, He H, et~al.
\newblock Giant anisotropic magnetoresistance and planar Hall effect in the
  Dirac semimetal {Cd$_3$As$_2$}\allowbreak[J].
\newblock \href{https://doi.org/10.1103/PhysRevB.97.201110}{Physical Review B,
  2018, 97\allowbreak (20): 201110}.

\bibitem[Jin et~al.(1994)Jin, Tiefel, McCormack, Fastnacht, Ramesh, and
  Chen]{Jin1994ColossalMR}
Jin S, Tiefel T~H, McCormack M, et~al.
\newblock Thousandfold Change in Resistivity in Magnetoresistive La-Ca-Mn-O
  Films\allowbreak[J].
\newblock \href{https://doi.org/10.1126/science.264.5157.413}{Science, 1994,
  264\allowbreak (5157): 413-415}.

\bibitem[Fontcuberta et~al.(1996)Fontcuberta, Mart{\'i}nez, Seffar, Pi{\~n}ol,
  Garc{\'i}a-Mu{\~n}oz, and Obradors]{Fontcuberta1996CMR}
Fontcuberta J, Mart{\'i}nez B, Seffar A, et~al.
\newblock Colossal magnetoresistance of ferromagnetic manganites: Structural
  tuning and mechanisms\allowbreak[J].
\newblock \href{https://doi.org/10.1103/PhysRevLett.76.1122}{Physical Review
  Letters, 1996, 76\allowbreak (7): 1122-1125}.

\bibitem[Ziman(1960)]{Ziman1960Electrons}
Ziman J~M.
\newblock Electrons and Phonons: The Theory of Transport Phenomena in
  Solids\allowbreak[M].
\newblock Oxford: Clarendon Press, 1960.

\bibitem[Ashcroft et~al.(1976)Ashcroft and Mermin]{AshcroftMermin1976}
Ashcroft N~W, Mermin N~D.
\newblock Solid State Physics\allowbreak[M].
\newblock New York: Holt, Rinehart and Winston, 1976.

\bibitem[Pippard(1989)]{Pippard1989Magnetoresistance}
Pippard A~B.
\newblock Magnetoresistance in Metals\allowbreak[M].
\newblock Cambridge: Cambridge University Press, 1989.

\bibitem[Shoenberg(1984)]{Shoenberg1984MagneticOscillations}
Shoenberg D.
\newblock Magnetic Oscillations in Metals\allowbreak[M].
\newblock Cambridge: Cambridge University Press, 1984.

\bibitem[Hurd(1972)]{Hurd1972Hall}
Hurd C~M.
\newblock The Hall Effect in Metals and Alloys\allowbreak[M].
\newblock New York: Plenum Press, 1972.

\bibitem[Luo et~al.(2015)Luo, Li, Dai, Miao, Shi, Ding, Taylor, Yarotski,
  Prasankumar, and Thompson]{Luo2015WTe2Hall}
Luo Y, Li H, Dai Y~M, et~al.
\newblock Hall effect in the extremely large magnetoresistance semimetal
  {WTe$_2$}\allowbreak[J].
\newblock \href{https://doi.org/10.1063/1.4935240}{Applied Physics Letters,
  2015, 107\allowbreak (18): 182411}.

\bibitem[Curtarolo et~al.(2012)Curtarolo, Setyawan, Wang, Xue, Yang, Taylor,
  Nelson, Hart, Sanvito, Buongiorno-Nardelli, Mingo, and
  Levy]{Curtarolo2012AFLOWLIB}
Curtarolo S, Setyawan W, Wang S, et~al.
\newblock {AFLOWLIB.ORG}: A distributed materials properties repository from
  high-throughput ab initio calculations\allowbreak[J].
\newblock \href{https://doi.org/10.1016/j.commatsci.2012.02.002}{Computational
  Materials Science, 2012, 58: 227-235}.

\bibitem[Jain et~al.(2013)Jain, Ong, Hautier, Chen, Richards, Dacek, Cholia,
  Gunter, Skinner, Ceder, and Persson]{Jain2013MaterialsProject}
Jain A, Ong S~P, Hautier G, et~al.
\newblock Commentary: The Materials Project: A materials genome approach to
  accelerating materials innovation\allowbreak[J].
\newblock \href{https://doi.org/10.1063/1.4812323}{APL Materials, 2013,
  1\allowbreak (1): 011002}.

\bibitem[Saal et~al.(2013)Saal, Kirklin, Aykol, Meredig, and
  Wolverton]{Saal2013OQMD}
Saal J~E, Kirklin S, Aykol M, et~al.
\newblock Materials Design and Discovery with High-Throughput Density
  Functional Theory: The Open Quantum Materials Database
  ({OQMD})\allowbreak[J].
\newblock \href{https://doi.org/10.1007/s11837-013-0755-4}{JOM, 2013,
  65\allowbreak (11): 1501-1509}.

\bibitem[Draxl et~al.(2019)Draxl and Scheffler]{Draxl2019NOMAD}
Draxl C, Scheffler M.
\newblock The {NOMAD} laboratory: from data sharing to artificial
  intelligence\allowbreak[J].
\newblock \href{https://doi.org/10.1088/2515-7639/ab13bb}{Journal of Physics:
  Materials, 2019, 2\allowbreak (3): 036001}.

\bibitem[Choudhary et~al.(2020)Choudhary, Garrity, Reid, DeCost, Biacchi,
  Hight~Walker, Trautt, Hattrick-Simpers, Kusne, Centrone, Davydov, Jiang,
  Pachter, Cheon, Reed, Agrawal, Qian, Sharma, Zhuang, Kalinin, Sumpter,
  Pilania, Acar, Mandal, Haule, Vanderbilt, Rabe, and
  Tavazza]{Choudhary2020JARVIS}
Choudhary K, Garrity K~F, Reid A~C~E, et~al.
\newblock The joint automated repository for various integrated simulations
  ({JARVIS}) for data-driven materials design\allowbreak[J].
\newblock \href{https://doi.org/10.1038/s41524-020-00440-1}{npj Computational
  Materials, 2020, 6\allowbreak (1): 173}.

\bibitem[Setyawan et~al.(2010)Setyawan and
  Curtarolo]{Setyawan2010HighThroughputBand}
Setyawan W, Curtarolo S.
\newblock High-throughput electronic band structure calculations: Challenges
  and tools\allowbreak[J].
\newblock \href{https://doi.org/10.1016/j.commatsci.2010.05.010}{Computational
  Materials Science, 2010, 49\allowbreak (2): 299-312}.

\bibitem[Ong et~al.(2013)Ong, Richards, Jain, Hautier, Kocher, Cholia, Gunter,
  Chevrier, Persson, and Ceder]{Ong2013Pymatgen}
Ong S~P, Richards W~D, Jain A, et~al.
\newblock Python Materials Genomics (pymatgen): A robust, open-source python
  library for materials analysis\allowbreak[J].
\newblock \href{https://doi.org/10.1016/j.commatsci.2012.10.028}{Computational
  Materials Science, 2013, 68: 314-319}.

\bibitem[Mathew et~al.(2017)Mathew, Montoya, Faghaninia, Dwarakanath, Aykol,
  Tang, Chu, Smidt, Bocklund, Horton, Dagdelen, Wood, Liu, Neaton, Ong,
  Persson, and Jain]{Mathew2017Atomate}
Mathew K, Montoya J~H, Faghaninia A, et~al.
\newblock Atomate: A high-level interface to generate, execute, and analyze
  computational materials science workflows\allowbreak[J].
\newblock \href{https://doi.org/10.1016/j.commatsci.2017.07.030}{Computational
  Materials Science, 2017, 139: 140-152}.

\bibitem[Huber et~al.(2020)Huber, Zoupanos, Uhrin, Talirz, Kahle,
  H{\"a}uselmann, Gresch, M{\"u}ller, Yakutovich, Andersen, Ramirez, Adorf,
  Gargiulo, Kumbhar, Passaro, Johnston, Merkys, Cepellotti, Mounet, Marzari,
  Kozinsky, and Pizzi]{Huber2020AiiDA}
Huber S~P, Zoupanos S, Uhrin M, et~al.
\newblock {AiiDA} 1.0, a scalable computational infrastructure for automated
  reproducible workflows and data provenance\allowbreak[J].
\newblock \href{https://doi.org/10.1038/s41597-020-00638-4}{Scientific Data,
  2020, 7\allowbreak (1): 300}.

\bibitem[Ricci et~al.(2017)Ricci, Chen, Aydemir, Snyder, Rignanese, Jain, and
  Hautier]{Ricci2017TransportDatabase}
Ricci F, Chen W, Aydemir U, et~al.
\newblock An ab initio electronic transport database for inorganic
  materials\allowbreak[J].
\newblock \href{https://doi.org/10.1038/sdata.2017.85}{Scientific Data, 2017,
  4\allowbreak (1): 170085}.

\bibitem[Fang et~al.(2024)Fang and Shao]{Fang2024WenzhouTE}
Fang Y, Shao H.
\newblock Wenzhou {TE}: {A} First-Principle-Calculated Thermoelectric Materials
  Database\allowbreak[J].
\newblock \href{https://doi.org/10.3390/ma17102200}{Materials, 2024,
  17\allowbreak (10): 2200}.

\bibitem[Na et~al.(2022)Na and Chang]{Na2022ThermoelectricDatabase}
Na G~S, Chang H.
\newblock A Public Database of Thermoelectric Materials and System-Identified
  Material Representation for Data-Driven Discovery\allowbreak[J].
\newblock \href{https://doi.org/10.1038/s41524-022-00897-2}{npj Computational
  Materials, 2022, 8\allowbreak (1): 214}.

\bibitem[Garrity et~al.(2021)Garrity and
  Choudhary]{Choudhary2021WannierHamiltonians}
Garrity K~F, Choudhary K.
\newblock Database of Wannier Tight-Binding Hamiltonians Using High-Throughput
  Density Functional Theory\allowbreak[J].
\newblock \href{https://doi.org/10.1038/s41597-021-00885-z}{Scientific Data,
  2021, 8\allowbreak (1): 106}.

\bibitem[Madsen et~al.(2006)Madsen and Singh]{Madsen2006BoltzTraP}
Madsen G~K~H, Singh D~J.
\newblock {BoltzTraP}. A code for calculating band-structure dependent
  quantities\allowbreak[J].
\newblock \href{https://doi.org/10.1016/j.cpc.2006.03.007}{Computer Physics
  Communications, 2006, 175\allowbreak (1): 67-71}.

\bibitem[Madsen et~al.(2018)Madsen, Carrete, and
  Verstraete]{Madsen2018BoltzTraP2}
Madsen G~K~H, Carrete J, Verstraete M~J.
\newblock BoltzTraP2, a program for interpolating band structures and
  calculating semi-classical transport coefficients\allowbreak[J].
\newblock \href{https://doi.org/10.1016/j.cpc.2018.05.010}{Computer Physics
  Communications, 2018, 231: 140-145}.

\bibitem[Yates et~al.(2007)Yates, Wang, Vanderbilt, and
  Souza]{Yates2007WannierInterpolation}
Yates J~R, Wang X, Vanderbilt D, et~al.
\newblock Spectral and {Fermi} surface properties from {Wannier}
  interpolation\allowbreak[J].
\newblock \href{https://doi.org/10.1103/PhysRevB.75.195121}{Physical Review B,
  2007, 75\allowbreak (19): 195121}.

\bibitem[Mostofi et~al.(2008)Mostofi, Yates, Lee, Souza, Vanderbilt, and
  Marzari]{Mostofi2008Wannier90}
Mostofi A~A, Yates J~R, Lee Y~S, et~al.
\newblock {wannier90}: A tool for obtaining maximally-localised {Wannier}
  functions\allowbreak[J].
\newblock \href{https://doi.org/10.1016/j.cpc.2007.11.016}{Computer Physics
  Communications, 2008, 178\allowbreak (9): 685-699}.

\bibitem[Marzari et~al.(2012)Marzari, Mostofi, Yates, Souza, and
  Vanderbilt]{Marzari2012WannierReview}
Marzari N, Mostofi A~A, Yates J~R, et~al.
\newblock Maximally localized {Wannier} functions: Theory and
  applications\allowbreak[J].
\newblock \href{https://doi.org/10.1103/RevModPhys.84.1419}{Reviews of Modern
  Physics, 2012, 84\allowbreak (4): 1419-1475}.

\bibitem[Zhang et~al.(2019)Zhang, Wu, Liu, and Yazyev]{Zhang2019FermiSurfaceMR}
Zhang S, Wu Q, Liu Y, et~al.
\newblock Magnetoresistance from Fermi surface topology\allowbreak[J].
\newblock \href{https://doi.org/10.1103/PhysRevB.99.035142}{Physical Review B,
  2019, 99\allowbreak (3): 035142}.

\bibitem[Liu et~al.(2009)Liu, Zhang, and Yao]{Liu2009MagneticTransport}
Liu Y, Zhang H~J, Yao Y.
\newblock Ab initio investigation of magnetic transport properties by {Wannier}
  interpolation\allowbreak[J].
\newblock \href{https://doi.org/10.1103/PhysRevB.79.245123}{Physical Review B,
  2009, 79\allowbreak (24): 245123}.

\bibitem[Ong(1991)]{Ong1991Hall}
Ong N~P.
\newblock Geometric interpretation of the weak-field Hall conductivity in
  two-dimensional metals with arbitrary {Fermi} surface\allowbreak[J].
\newblock \href{https://doi.org/10.1103/PhysRevB.43.193}{Physical Review B,
  1991, 43\allowbreak (1): 193-201}.

\bibitem[Zhang et~al.(2024)Zhang, Liu, Pi, Fang, Weng, and
  Wu]{Zhang2024ComplexHall}
Zhang S, Liu Z, Pi H, et~al.
\newblock Complex field-, temperature-, and angle-dependent {Hall} effects from
  intrinsic {Fermi} surface revealed by first-principles
  calculations\allowbreak[J].
\newblock \href{https://doi.org/10.1103/PhysRevB.110.205132}{Physical Review B,
  2024, 110\allowbreak (20): 205132}.

\bibitem[Pi et~al.(2024)Pi, Xu, Lin, Zhang, Zhao, Zhang, Weng, Chen, and
  Wu]{Pi2024RuHall}
Pi H, Xu H, Lin T, et~al.
\newblock Sign reversal of {Hall} effect in single-crystalline semimetal
  ruthenium thin films\allowbreak[J].
\newblock \href{https://doi.org/10.1103/PhysRevB.110.235123}{Physical Review B,
  2024, 110\allowbreak (23): 235123}.

\bibitem[Pi et~al.(2024)Pi, Zhang, Xu, Fang, Weng, and Wu]{Pi2024ZrTe5}
Pi H, Zhang S, Xu Y, et~al.
\newblock First principles methodology for studying magnetotransport in narrow
  gap semiconductors with {ZrTe$_5$} example\allowbreak[J].
\newblock \href{https://doi.org/10.1038/s41524-024-01459-4}{npj Computational
  Materials, 2024, 10\allowbreak (1): 276}.

\bibitem[Peng et~al.(2025)Peng, Liu, Zhang, Zhou, Sun, Su, Wu, Zhou, Liu, Li,
  Wang, Yang, Chen, Li, Xi, Du, Jiao, Wu, and Fang]{Peng2025RuO2Scaling}
Peng X, Liu Z, Zhang S, et~al.
\newblock Universal scaling behavior of transport properties in non-magnetic
  {RuO$_2$}\allowbreak[J].
\newblock \href{https://doi.org/10.1038/s43246-025-00905-0}{Communications
  Materials, 2025, 6\allowbreak (1): 177}.

\bibitem[Liu et~al.(2024)Liu, Zhang, Fang, Weng, and
  Wu]{Liu2024MagneticMagnetotransport}
Liu Z, Zhang S, Fang Z, et~al.
\newblock Combined first-principles and {Boltzmann} transport theory
  methodology for studying magnetotransport in magnetic
  materials\allowbreak[J].
\newblock \href{https://doi.org/10.1103/PhysRevResearch.6.043185}{Physical
  Review Research, 2024, 6\allowbreak (4): 043185}.

\bibitem[Peng et~al.(2025)Peng, Wang, Zhang, Zhou, Sun, Su, Wu, Zhou, Liu,
  Wang, Yang, Chen, Fang, Du, Jiao, Wu, and Fang]{Peng2025CrSbScaling}
Peng X, Wang Y, Zhang S, et~al.
\newblock Scaling behavior of magnetoresistance and Hall resistivity in the
  altermagnet {CrSb}\allowbreak[J].
\newblock \href{https://doi.org/10.1103/PhysRevB.111.144402}{Physical Review B,
  2025, 111\allowbreak (14): 144402}.

\bibitem[Zhang et~al.(2025)Zhang, Fang, Weng, and Wu]{Zhang2025RhoTInnovation}
Zhang S, Fang Z, Weng H, et~al.
\newblock The inadequacy of the $\rho$-$T$ curve for phase transitions in the
  presence of magnetic fields\allowbreak[J].
\newblock \href{https://doi.org/10.1016/j.xinn.2025.100837}{The Innovation,
  2025, 6\allowbreak (5): 100837}.

\bibitem[Chambers(1952)]{Chambers1952Transport}
Chambers R~G.
\newblock The kinetic formulation of conduction problems\allowbreak[J].
\newblock \href{https://doi.org/10.1088/0370-1298/65/6/114}{Proceedings of the
  Physical Society. Section A, 1952, 65\allowbreak (6): 458-459}.

\bibitem[Kresse et~al.(1993)Kresse and Hafner]{Kresse1993VASP}
Kresse G, Hafner J.
\newblock Ab initio molecular dynamics for liquid metals\allowbreak[J].
\newblock \href{https://doi.org/10.1103/PhysRevB.47.558}{Physical Review B,
  1993, 47\allowbreak (1): 558-561}.

\bibitem[Kresse et~al.(1996)Kresse and Furthm{\"u}ller]{Kresse1996Efficiency}
Kresse G, Furthm{\"u}ller J.
\newblock Efficiency of ab-initio total energy calculations for metals and
  semiconductors using a plane-wave basis set\allowbreak[J].
\newblock \href{https://doi.org/10.1016/0927-0256(96)00008-0}{Computational
  Materials Science, 1996, 6\allowbreak (1): 15-50}.

\bibitem[Kresse et~al.(1996)Kresse and Furthm{\"u}ller]{Kresse1996VASP}
Kresse G, Furthm{\"u}ller J.
\newblock Efficient iterative schemes for ab initio total-energy calculations
  using a plane-wave basis set\allowbreak[J].
\newblock \href{https://doi.org/10.1103/PhysRevB.54.11169}{Physical Review B,
  1996, 54\allowbreak (16): 11169-11186}.

\bibitem[Perdew et~al.(1996)Perdew, Burke, and Ernzerhof]{Perdew1996PBE}
Perdew J~P, Burke K, Ernzerhof M.
\newblock Generalized Gradient Approximation Made Simple\allowbreak[J].
\newblock \href{https://doi.org/10.1103/PhysRevLett.77.3865}{Physical Review
  Letters, 1996, 77\allowbreak (18): 3865-3868}.

\bibitem[Marzari et~al.(1997)Marzari and Vanderbilt]{Marzari1997MLWF}
Marzari N, Vanderbilt D.
\newblock Maximally localized generalized Wannier functions for composite
  energy bands\allowbreak[J].
\newblock \href{https://doi.org/10.1103/PhysRevB.56.12847}{Physical Review B,
  1997, 56\allowbreak (20): 12847-12865}.

\bibitem[Souza et~al.(2001)Souza, Marzari, and Vanderbilt]{Souza2001Wannier}
Souza I, Marzari N, Vanderbilt D.
\newblock Maximally localized Wannier functions for entangled energy
  bands\allowbreak[J].
\newblock \href{https://doi.org/10.1103/PhysRevB.65.035109}{Physical Review B,
  2001, 65\allowbreak (3): 035109}.

\bibitem[Mostofi et~al.(2014)Mostofi, Yates, Pizzi, Lee, Souza, Vanderbilt, and
  Marzari]{Mostofi2014Wannier90}
Mostofi A~A, Yates J~R, Pizzi G, et~al.
\newblock An updated version of wannier90: A tool for obtaining
  maximally-localised Wannier functions\allowbreak[J].
\newblock \href{https://doi.org/10.1016/j.cpc.2014.05.003}{Computer Physics
  Communications, 2014, 185\allowbreak (8): 2309-2310}.

\bibitem[Pizzi et~al.(2020)Pizzi, Vitale, Arita, Bl{\"u}gel, Freimuth,
  G{\'e}ranton, Gibertini, Gresch, Johnson, Koretsune, Iba{\~n}ez-Azpiroz, Lee,
  Lihm, Marchand, Marrazzo, Mokrousov, Mustafa, Nohara, Nomura, Paulatto,
  Ponc{\'e}, Ponweiser, Qiao, Th{\"o}le, Tsirkin, Wierzbowska, Marzari,
  Vanderbilt, Souza, Mostofi, and Yates]{Pizzi2020Wannier90}
Pizzi G, Vitale V, Arita R, et~al.
\newblock {Wannier90} as a community code: new features and
  applications\allowbreak[J].
\newblock \href{https://doi.org/10.1088/1361-648X/ab51ff}{Journal of Physics:
  Condensed Matter, 2020, 32\allowbreak (16): 165902}.

\bibitem[Wu et~al.(2018)Wu, Zhang, Song, Troyer, and
  Soluyanov]{Wu2018WannierTools}
Wu Q, Zhang S, Song H~F, et~al.
\newblock {WannierTools}: An open-source software package for novel topological
  materials\allowbreak[J].
\newblock \href{https://doi.org/10.1016/j.cpc.2017.09.033}{Computer Physics
  Communications, 2018, 224: 405-416}.

\bibitem[Togo et~al.(2023)Togo, Chaput, Tadano, and Tanaka]{Togo2023Phonopy}
Togo A, Chaput L, Tadano T, et~al.
\newblock Implementation strategies in phonopy and phono3py\allowbreak[J].
\newblock \href{https://doi.org/10.1088/1361-648X/acd831}{Journal of Physics:
  Condensed Matter, 2023, 35\allowbreak (35): 353001}.

\bibitem[Zhang et~al.(2018)Zhang, Zhang, Li, Koepernik, Yao, and
  Zhang]{Zhang2018AutoWannier}
Zhang Z, Zhang R~W, Li X, et~al.
\newblock High-Throughput Screening and Automated Processing toward Novel
  Topological Insulators\allowbreak[J].
\newblock \href{https://doi.org/10.1021/acs.jpclett.8b02800}{The Journal of
  Physical Chemistry Letters, 2018, 9\allowbreak (21): 6224-6231}.

\bibitem[Collaudin et~al.(2015)Collaudin, Fauqu{\'e}, Fuseya, Kang, and
  Behnia]{Collaudin2015BiAMR}
Collaudin A, Fauqu{\'e} B, Fuseya Y, et~al.
\newblock Angle Dependence of the Orbital Magnetoresistance in
  {Bismuth}\allowbreak[J].
\newblock \href{https://doi.org/10.1103/PhysRevX.5.021022}{Physical Review X,
  2015, 5\allowbreak (2): 021022}.

\bibitem[Pavlosiuk et~al.(2016)Pavlosiuk, Swatek, and
  Wi{\'s}niewski]{Pavlosiuk2016YSbHall}
Pavlosiuk O, Swatek P, Wi{\'s}niewski P.
\newblock Giant magnetoresistance, three-dimensional {Fermi} surface and origin
  of resistivity plateau in {YSb} semimetal\allowbreak[J].
\newblock \href{https://doi.org/10.1038/srep38691}{Scientific Reports, 2016,
  6\allowbreak (1): 38691}.

\bibitem[Huang et~al.(2023)Huang, Lin, Lv, Song, Luo, Lu, Zhu, and
  Sun]{Huang2023MoAlBMR}
Huang Y, Lin S, Lv H, et~al.
\newblock Large 3D anisotropy of magnetoresistance in {MoAlB}\allowbreak[J].
\newblock \href{https://doi.org/10.1016/j.mtphys.2023.101060}{Materials Today
  Physics, 2023, 33: 101060}.

\bibitem[Momma et~al.(2011)Momma and Izumi]{Momma2011VESTA}
Momma K, Izumi F.
\newblock {VESTA 3} for three-dimensional visualization of crystal, volumetric
  and morphology data\allowbreak[J].
\newblock \href{https://doi.org/10.1107/S0021889811038970}{Journal of Applied
  Crystallography, 2011, 44\allowbreak (6): 1272-1276}.

\bibitem[Kawamura(2019)]{Kawamura2019FermiSurfer}
Kawamura M.
\newblock {FermiSurfer}: {Fermi}-surface viewer providing multiple
  representation schemes\allowbreak[J].
\newblock \href{https://doi.org/10.1016/j.cpc.2019.01.017}{Computer Physics
  Communications, 2019, 239: 197-203}.

\end{thebibliography}
\end{document}